\documentclass[pre,reprint,amsmath,amssymb]{revtex4-2}
\usepackage[T1]{fontenc}
\usepackage{lmodern}
\usepackage{graphicx}
\usepackage{bm}
\usepackage[colorlinks=true,linkcolor=blue!50!black,citecolor=blue!50!black,urlcolor=blue!50!black]{hyperref}
\input{smlabels}
\usepackage{xcolor}
\graphicspath{{figures/}}
\newcommand{\ave}[1]{\langle #1\rangle}

\makeatletter\let\inputtable\@@input\makeatother
\begin{document}

\title{Wealth does not trickle down:\\
a calibrated model of a century of wealth dynamics in the United States
and France}

\author{Alejandro M. F. Rivas}
\affiliation{Departamento de F\'{\i}sica Te\'orica (DFTIFSC), Comisi\'on Nacional de Energ\'{\i}a At\'omica (CNEA) and CONICET, Buenos Aires, Argentina}

\date{\today}

\begin{abstract}
The United States and France are among the wealthiest nations in the world.
Yet wealth concentration, which fell for half a century, has risen again,
above all in the United States.
We calibrate a wealth-exchange model from statistical physics on their
wealth shares from 1913 to 2020, and use it to ask how fast the distribution
responds to policy and which forces concentrated wealth. Agents trade in
pairs, earn wages and returns, save part of their income and see their
assets revalued. Taxes, wages, saving rates and asset prices are taken from
data, and eight parameters are fitted with approximate Bayesian computation.
The model follows the fall of wealth concentration until 1980 and its rise
afterwards. Policy acts at two speeds, fixed by the exchange dynamics,
not by the policy itself. After a change, the distribution relaxes in two modes,
in both countries: a fast one, within a decade, between the poorer
half and the top 10--1\%, and a slow one, over a generation, between the
middle class and the top 1\%. Shocks to asset prices, by contrast, act at
once. Since 1980, the richer the group, the faster its wealth grew: the
poorer half of Americans gained 19\%, the richest 0.01\% twelvefold. The tide
did not lift all boats. Nor did lower top tax rates trickle down. With top
taxes protecting the poorer side of each exchange, as the economic evidence
suggests, the model finds that the US tax cuts left the poorer half poorer,
and that France would have done the same to its own poorer half by copying
them. The fall of middle-class saving and the stock-market boom concentrated
wealth as much. In the model, the minimum wage did not change wealth: the
poorer half saves almost nothing. At the very top, measured effective tax
rates reproduce the mid-century compression, but the model keeps the shape
of the 1913 tail for a century, while the data change it within twenty
years. Models calibrated on data can tell which levers matter and how long
they take. They must also say where they fail.
\end{abstract}

\maketitle

\section{Introduction}

The United States and France are two of the most developed economies in the
world. Both grew a great deal over the last century. Yet in both, wealth is
very unequally shared. In 2020 the richest 1\% of American adults owned 35\%
of all net wealth, and the poorer half owned less than 1\%
\cite{wid2025}. Growth alone has not solved the problem.

Two ideas are often used to argue that it will. The first is the
\emph{trickle-down} theory: if those at the top earn and keep more, for
instance through lower taxes, the gains will reach everybody else. The
second is the image of the rising tide that \emph{lifts all boats}: when the
economy grows, all groups gain together. We treat both as testable claims
about how wealth moves between groups over time. The trickle-down claim has
two parts. Lower top taxes may change how existing income and wealth are
shared, and they may raise growth. Our model takes growth from the data, so
it tests only the first part. For the second we rely on direct empirical
evidence \cite{hope2022}.

To act on inequality, describing it is not enough. One must know which
mechanism weighs most, by how much, and how fast a policy works. An
uncalibrated model can tell almost any story. A model calibrated on
historical data, and tested on data it has not seen, can be used as a
laboratory to compare policies before acting. This is the \emph{numerical
experimentation} proposed in the 1960s by Oscar Varsavsky and coworkers
\cite{domingo1967,varsavsky1971,castro2015}. To be useful, such a model must
separate what policy can change from what it cannot, and state its
uncertainties.

Two traditions model the distribution of wealth. In economics, random
growth models explain the Pareto tail of wealth by multiplicative shocks to
returns and earnings \cite{benhabib2011,benhabib2018}. Gabaix, Lasry, Lions
and Moll showed that the simplest of them change too slowly to explain how
fast top inequality rose in the United States \cite{gabaix2016}.
Quantitative models with many heterogeneous households have since been
used to sort the causes of that rise. They point to the fall of tax
progressivity, the spread of wages, transfers and the returns on assets
\cite{kaymak2016,hubmer2021}. These models start from optimizing households
and are calibrated on selected moments, usually from 1960 on.

In physics, exchange models describe an economy as a gas of agents that
trade in pairs \cite{yakovenko2009,chakrabarti2013,greenberg2024}. Simple
rules already produce an exponential body and a Pareto tail
\cite{dragulescu2000,chakraborti2000,chatterjee2004,bouchaud2000}. In the
``Yard-Sale'' rule, the stake is a fraction of the poorer agent's wealth;
this rule concentrates all wealth in a few hands, even when every trade is
fair \cite{hayes2002,moukarzel2007,boghosian2015}; any binary exchange that gives every agent the same chances ends in this ``thermal death of the market'' \cite{cardoso2021,cardoso2023}. A small bias in favour of
the poorer agent, read as social protection or taxation, prevents it
\cite{iglesias2004,caon2007,cardoso2020,iglesias2021}. These models are
usually compared with the shape of the distribution in a given year, or
fitted with their long-run solution, year by year \cite{li2019}. A long-run
fit cannot tell how fast the economy responds to a change. Relaxation itself
has been studied in such models, as the approach to equilibrium from an
arbitrary start \cite{patriarca2007,kargupta2008}, and after protection is
switched off and on again, which leaves hysteresis \cite{cardoso2020}. These
studies use stylized parameters; they do not ask which times a model
calibrated on history has, nor which groups exchange wealth at each time. A few studies
have followed recent US trajectories with agent models: from 1988 to 2012
\cite{vallejos2018}, and from 1990 to 2022 by assimilating monthly data
\cite{oswald2025}. Whether a rising tide lifts all boats has also been
studied in exchange models with growth, without data
\cite{liu2013,kohlrausch2026}.

Here we join the two. We take the exchange model of physics, driven by the
series that economists have measured: tax rates, asset prices, wages and the
saving rates of each wealth group \cite{saez2016,garbinti2021}. We fit a
single trajectory per country, from 1913 to 2020, with approximate Bayesian
computation. Eight parameters are fitted. Every other quantity comes from
data, or is a fixed assumption whose effect we test. We test which ingredients the data need, predict decades the
model has not seen, compute alternative histories and measure how long each
policy takes to act. The approach adds three things to the economic models:
a full century rather than a few decades, the uncertainty of every result,
and France as a second country that shares
all parameters but the borrowing limit. To our knowledge, no kinetic
exchange model has been fitted before to a century of wealth data, for two
countries at once, with the uncertainty of its parameters.

The main physical lesson of the paper is this:
policy acts at two speeds, fixed by the exchange dynamics, not by the policy
itself. After a change, the distribution does not relax with one time but
with two. The times do not depend on the policy, and they are similar in
both countries. A fast mode, within a decade, moves wealth between the
poorer half and the top 10--1\%. A slow mode, over a generation, moves it
between the middle 40\% and the top 1\%. Policies change the yearly
flows: taxes tilt the exchanges, wages and saving change income. Their
effect builds up on these two times. Shocks to the stock of wealth, such as
asset-price booms, act at once (Sec.~\ref{sec:times}).

The other results are these. The model follows a century of wealth shares in
both countries (Sec.~\ref{sec:fit}). The tide did not lift all boats: after
1980 wealth grew faster the richer the group, in the data and in the model.
Nor did lower taxes trickle down: with top taxes protecting the poorer side
of each exchange, as the economic evidence suggests, lower top taxes left
the US poorer half poorer, and would have done the same in France
(Sec.~\ref{sec:trickle}). The
fall of middle-class saving and the stock-market boom concentrated wealth as
much (Sec.~\ref{sec:routes}). Hubmer, Krusell and Smith, with a very
different model, also single out the fall of tax progressivity and the
returns on assets \cite{hubmer2021}. Wages, in the model, do not change
wealth, because the poorer half saves almost nothing. And the very top keeps the memory of its
history much longer than the data allow (Sec.~\ref{sec:top}), a sharper
form of the problem raised by Gabaix and coworkers \cite{gabaix2016}.

\section{Model}
\label{sec:model}

\subsection{The picture}

The model describes a country as a set of $N$ adults, or \emph{agents}
($N=10^4$ in the fit). Each agent $i$ owns a net wealth $w_i$: assets minus
debts. We measure wealth in units of the mean wealth per adult, and keep
this mean equal to 1 at all times. The model therefore describes how wealth
is \emph{shared}, not how much there is.

One year of the model has three steps, in this order.
\begin{enumerate}
\item \emph{Deals} (Sec.~\ref{sec:deals}). Agents meet in random pairs, and
wealth moves from one to the other. This happens $\nu$ times per year
(Sec.~\ref{sec:time}). Social protection tilts each deal toward the poorer
agent; it depends on the top tax rate (Sec.~\ref{sec:taxes}).
\item \emph{Revaluation} (Sec.~\ref{sec:assets}). Asset prices raise or
lower the value of what agents own.
\item \emph{Income and saving} (Sec.~\ref{sec:income}). Agents earn a wage
and a return on what they own, and save part of this income.
\end{enumerate}
At the end of each year we record the shares of total wealth owned by the
top 1\%, the top 10\% and the poorer half. Inflation, explicit transfers and
inheritance are left out (Sec.~\ref{sec:discussion}).
Table~\ref{tab:params} lists every quantity, with its meaning and the origin
of its value.

\subsection{Deals}
\label{sec:deals}

Deals use the wealth that an agent can put at stake, $W_i=w_i+\kappa$, where
$\kappa\ge0$ is the borrowing limit (Sec.~\ref{sec:debt}). Without borrowing,
$W_i=w_i$. In a deal between agents $i$ and $j$, the amount that changes
hands is
\begin{equation}
\Delta W=\min\left[(1-\beta_i)W_i,\,(1-\beta_j)W_j\right].
\label{eq:dw}
\end{equation}
$\beta_i$ is the fraction of its wealth that agent $i$ never puts at stake in
a single deal. We call it \emph{risk aversion}, or prudence. It is drawn once
for each agent and kept for life (Sec.~\ref{sec:fixed}). The amount is the
smaller of what the two agents put at stake, so nobody can give up more than
it risks. Because the poorer agent usually puts less at stake, the amount is
set by the poorer side, together with the prudence of each agent. This is
the ``Yard-Sale'' rule
\cite{hayes2002,iglesias2004}.

A deal stands for any transaction after which net wealth has moved from one
agent to the other. This includes fair exchanges in which wealth is traded
for goods or services that are consumed: the seller's wealth grows and the
buyer's falls, though nobody was cheated. It also includes exchanges at
prices away from value, and investments whose value changes afterwards. The
model does not tell these cases apart: it follows only how much wealth
changes hands, and in which direction. The wealth moves toward the poorer of
the two with probability
\begin{equation}
p=\frac12+f\,\frac{|W_i-W_j|}{W_i+W_j}.
\label{eq:p}
\end{equation}
If $f=0$, the direction of every deal is a fair coin flip. Even then, wealth
ends up in very few hands \cite{boghosian2015,moukarzel2007}. The reason is
simple. A poor agent who gives up wealth in a deal gives up a large part of
what it has. A rich agent who gives up the same amount hardly notices.

Many exchange models add a term that favours the richer agent, for its
better information or market power \cite{boghosian2017,li2019}. We tested it
and the data do not need it (Sec.~\ref{sec:ingredients}). Once observed
saving and asset prices are included, the concentrating force of the
model comes from them.

\subsection{Social protection and taxes}
\label{sec:taxes}

The term in $f$ tilts each deal in favour of the poorer agent, more so when
the wealth gap is large. We call $f$ \emph{social protection}. Like the
deals themselves, it creates no wealth: it only changes the odds, so that on
average a little wealth moves from the richer to the poorer agent in each
deal. It summarizes whatever makes real exchanges less of a pure gamble for
the poor \cite{iglesias2004,cardoso2020}: progressive taxes and transfers,
public education and health, labour law, but also forces that do not depend
on the top tax rate, such as lower tax brackets and other taxes, the
division of estates among heirs, the dissipation of large fortunes, and the
rules that limit what anyone can lose in a single transaction (limited
liability, bankruptcy). An example: if $f=0.2$ and one agent is
twice as rich as the other, the wealth moves toward the poorer one with
probability
$0.5+0.2/3\approx0.57$.

We link the protection to tax policy:
\begin{equation}
f(t)=a+b_y\,\tau_y(t).
\label{eq:f}
\end{equation}
$\tau_y(t)$ is the \emph{top marginal income tax rate}: the share that the
richest taxpayers pay on each additional unit of income. It is observed year
by year (Sec.~\ref{sec:data}). We use it as an indicator of how progressive a
country's institutions are; we do not model the tax collection itself. We choose it because it is available for both countries over the whole
century, and because it moved strongly over that time. The link is linear because it is the
simplest form, and the data cannot support a richer one. The
\emph{baseline protection} $a$ is the protection that would exist with no top
tax at all: it collects the forces of the list above that do not move with
the top rate. Without it, protection would be close to zero in 1913, when
the US top rate was 7\%, and little would stop the deals from concentrating
wealth. The \emph{tax coupling} $b_y$ says how much one unit of tax rate
adds to it. For example, with $b_y=0.15$, raising the top rate from 30\% to
70\% raises $f$ by 0.06. These two coefficients cannot be measured directly;
they are fitted. We call them \emph{transmission} parameters, since they
translate a policy into its effect. We require $b_y\ge0$. A negative coupling would mean that
high top rates weaken the protection of poorer agents, as one reading of
supply-side arguments would have it; cross-country studies find instead that cuts in top rates
raise top shares but not growth or employment
\cite{piketty2014aej,hope2022}. A fit that allows $b_y<0$ is discussed in
Sec.~\ref{sec:trickle}. Protection is kept between 0 and 0.5; the upper limit keeps $p\le1$ in
Eq.~(\ref{eq:p}).

\subsection{Income and saving}
\label{sec:income}

Each year, after the deals and the revaluation of assets, every agent
receives an income and saves part of it.

\paragraph{Units.} Income is measured in the same units as wealth, the
mean wealth per adult. The observed
ratio of household wealth to national income, $\beta_h(t)$, says how many
years of income the country has accumulated \cite{wid2025}. It rose from
about 3 in 1980 to about 6 in 2020 in both countries. In our units the mean
income per adult is therefore $1/\beta_h(t)$. A share $L(t)$ of it is paid
as wages, and the rest, $1-L(t)$, as returns on capital; $L(t)$ is also
observed \cite{wid2025}. The income of agent $i$ is
\begin{equation}
y_i=\frac{L(t)}{\beta_h(t)}\,\ell_i+\frac{1-L(t)}{\beta_h(t)}\,\frac{w_i^{+}}{\ave{w^{+}}}.
\label{eq:income}
\end{equation}

\paragraph{Wages.} $\ell_i$ is the wage of agent $i$ relative to the mean
wage, so $\ave{\ell}=1$. Each year the wages are set so that the poorer half,
the top 10\% and the top 1\% of wage earners receive their observed shares
of total wages \cite{wid2025}. Within each of the poorer half, the middle 40\% and
the top 10--1\%, all wages are equal; within the top 1\% they follow a Pareto law
with exponent 2.5. Which agent earns which wage is set by its rank in the
wage ladder. Ranks are drawn at random at the start, independent of wealth,
because the joint distribution of wages and wealth in 1913 is not known.
Each year 5\% of the agents draw a new rank: this stands for wage mobility
over a working life. Both numbers are fixed assumptions; changing them
within wide ranges moves the 2020 top 1\% share by at most 0.7 points (SM
Sec.~\ref{S-sec:checks}).

\paragraph{Returns.} $w_i^{+}=\max(w_i,0)$ is the positive part of the
agent's wealth, and $\ave{w^{+}}$ its mean over all agents. Every unit of
positive wealth earns the same return, $(1-L)/(\beta_h\ave{w^{+}})$. Agents
in debt receive no return and pay no interest (Sec.~\ref{sec:debt}).
Differences in returns between rich and poor enter through the revaluation
of assets (Sec.~\ref{sec:assets}).

\paragraph{Saving.} The agent saves a fraction $\varphi\,s_{G(i)}(t)$ of its
income:
\begin{equation}
w_i\to\frac{w_i+\varphi\,s_{G(i)}(t)\,y_i}{1+\ave{\varphi\,s\,y}}.
\label{eq:saving}
\end{equation}
$G(i)$ is the agent's group in the current wealth ranking: the poorer half,
the middle 40\%, the top 10--1\% or the top 1\%. $s_G(t)$ is the observed saving
rate of that group, as a fraction of its income (SM Fig.~\ref{S-fig:saving}).
The numerator adds the saving to the agent's wealth. The denominator divides
all wealth by the same factor, so that the mean stays 1: saving that raises
everybody's wealth in proportion does not change the shares. A negative rate
means that the group spends more than its income. It cannot push an agent
below its borrowing limit.

\paragraph{Where the saving rates come from.} For each group and year, the
``synthetic saving rate'' is the fraction of its income that the group must
have saved to explain the change of its wealth, once the effect of asset
prices is removed. We take them from Saez and Zucman for the United States
\cite{saez2016}, and from Garbinti, Goupille-Lebret and Piketty for France
\cite{garbinti2021}. They differ strongly across groups. In France since
1984, the top 1\% saves 28\% of its income, the poorer half 0.7\%. The poorer
half and the middle class saved much more before 1980. The French rates are
measured only from 1970 on. Before 1970 we extend the 1970--1984 values
back, an assumption we test (Sec.~\ref{sec:fit}).

\paragraph{The saving factor.} The measured rates refer to incomes as
defined in the national accounts, which include items the model leaves out,
such as transfers and taxes; and the early French rates are extrapolated. So
we do not impose them. A single factor $\varphi$ scales all rates, in both
countries and all years. With $\varphi=1$ the model uses the rates as
measured. We fit $\varphi$, to let the data say how much of the measured
saving the model needs (Sec.~\ref{sec:fit}).

\paragraph{Growth.} The model has no production. National income, its split
between wages and returns, and the wealth--income ratio are all taken from
data. Growth enters only through them: it does not respond to taxes or to
inequality.

\subsection{Asset prices}
\label{sec:assets}

Rich households own mostly company shares; the middle class owns mostly its
house \cite{garbinti2021,saez2016}. So when stock prices rise faster than
house prices, the rich gain relative to the rest. A gain common to all assets raises every wealth in the same proportion and
leaves the shares unchanged. Only the difference between the gains of
equity and housing moves the shares. Each year, after the deals, the wealth
of every agent with positive wealth changes as
\begin{equation}
w_i\to w_i\left[1+\alpha\,s_i\,g(t)\right],\qquad s_i=\frac{w_i}{w_i+k_s}.
\label{eq:reval}
\end{equation}
$g(t)$ is the observed capital gain of equity in that year minus that of
housing \cite{jorda2019}. $s_i$ is the share of equity in the agent's
portfolio. It is small for the poor and close to 1 for the rich: an agent
with $k_s$ times the mean wealth holds half of its wealth in shares. The
\emph{pass-through} $\alpha$ is the fraction of the observed gain that
reaches household portfolios. One expects it below 1: households hold part
of their assets indirectly, and price indices cover only part of what they
own. Debts are not revalued: they keep their value in units of the mean, so
revaluation only redistributes among agents with positive wealth. After the
revaluation, the positive wealth of
all agents is rescaled by a common factor, so that the mean net wealth stays
1. $\alpha$ and $k_s$ cannot be measured directly; they are fitted.

\subsection{Debt}
\label{sec:debt}

Since about 2010, the poorer half of Americans has had almost zero, or even
negative, net wealth \cite{saez2016,wid2025}. To allow this, agents may
borrow down to a net wealth of $-\kappa$, in units of the mean wealth;
$\kappa$ is the \emph{borrowing limit}. In the deals, agents act with the
shifted wealth $W_i=w_i+\kappa\ge0$, as in the affine wealth model
\cite{li2019}: an agent with no net wealth can still trade, as a person who
can borrow still buys and sells. Debts earn no return, pay no interest
(Sec.~\ref{sec:income}) and are not revalued (Sec.~\ref{sec:assets}).
Saving cannot push an agent below $-\kappa$. The limit is fitted separately
for each country, because access to credit differs between them.

\subsection{Time}
\label{sec:time}

The model has its own clock. In one Monte Carlo step, all agents are paired
at random and each pair makes one deal. The \emph{trading frequency} $\nu$
is the number of such steps per year; when it is not an integer, its
fractional part is the probability of one extra step in a given year. It
sets how fast the deals reshape the distribution. Its value cannot be taken
from data: a deal in the model is an abstraction, not a countable
transaction. It is fitted, and it is fixed by the speed of the historical
responses, above all by the rise of inequality after 1980.

\subsection{Forces and flows, in short}
\label{sec:forces}

The model has two kinds of ingredients. The first are \emph{internal}: they
move wealth between agents and conserve it. The deals concentrate wealth
even when they are fair, because the poorer agent risks a larger part of
what it has. Protection spreads it, by tilting the odds toward the poorer
agent. Nobody has an advantage built in: concentration comes from the
multiplicative nature of the gamble, and its limit from the tilt. The second
kind are \emph{external} flows, taken from the data once a year:
revaluation, which favours large portfolios; saving, which adds more to the
groups that save more; and wages. After them the wealth is rescaled to mean
1, so growth itself drops out and only who grows faster than the average
remains. The fit tells how much of each the century requires.

\subsection{Fixed assumptions}
\label{sec:fixed}

Some choices are not fitted. We fix them, and then test how much they matter
(SM Sec.~\ref{S-sec:importance}). The most important is the distribution of risk
aversion: $\beta_i$ uniform between 0 and 1, the standard choice in this
family of models \cite{iglesias2004,caon2007}. No data used here measure it.
Each simulation starts from the observed 1913 shares. Inside the poorer
half, the middle 40\% and the top 10--1\%, the initial wealth is equal; inside
the top 1\% it follows a Pareto law with exponent 1.5, close to empirical
estimates for large fortunes \cite{klass2006,vermeulen2018}. How this state
is reached is described in Sec.~\ref{sec:data}. Other choices, such as the
number of agents, the shape of the wage distribution and the wage mobility,
have little effect (SM Sec.~\ref{S-sec:checks}).

\subsection{What policy can change, and what it cannot}
\label{sec:levers}

Table~\ref{tab:params} sorts every quantity by its role.
\emph{Policy instruments}, such as the top income tax rate, are set
directly by governments. They enter as observed series and are the levers
of our alternative histories. \emph{Transmission parameters} say how policy acts: the baseline
protection $a$ and the coupling $b_y$, which says how strongly the tax rate
turns into protection. \emph{Properties of the economy} are set by its
institutions, its markets and its history: the trading frequency $\nu$, the
reach of asset prices ($\alpha$, $k_s$) and the capacity to borrow
($\kappa$). Both kinds change only through slow reforms. They cannot be
measured, so they are fitted. \emph{Observed behaviour}, such as saving
rates, wages and asset prices, is taken as given. One fitted factor,
$\varphi$, corrects the saving data themselves (Sec.~\ref{sec:income}).

The model is therefore open-loop. Policy enters directly only through the
top tax rate and wages. Much real policy acts instead on saving and asset
prices, through housing, pensions, credit, the taxation of capital gains and
financial regulation. Here these flows are data: the model can tell how much
each of them moves wealth, but not how policy moves them. A wage, for
instance, reaches wealth only through saving, and with the observed saving
rates of the poorer half, close to zero after 1980, it barely does (SM
Sec.~\ref{S-sec:levers}).

History enters through the starting point: each run starts from the observed
distribution of 1913, the end of the Gilded Age and of the Belle \'Epoque.
How long the economy remembers it is itself a result (Sec.~\ref{sec:top}).
The network of trades is an assumption: any two agents can trade. Real
exchanges are segmented by markets and social classes, and the fitted $a$
and $\nu$ are averages over that structure.

\begin{table*}
\caption{\label{tab:params}All quantities of the final model: meaning, role,
and origin of their values. Fitted values are medians and 90\% intervals.
Wealth and income are in units of the mean wealth per adult.}
\begin{ruledtabular}
\begin{tabular}{llll}
Symbol & Meaning in economic terms & Origin of the value & Value\\
\hline
\multicolumn{4}{l}{\emph{Policy instruments (observed inputs, set by governments)}}\\
$\tau_y(t)$ & top marginal income tax rate & data \cite{piketty2014} & US 7--94\%, FR 0--72\%\\
$m(t)$ & minimum wage over median wage (alternative histories only) & data, SM Sec.~\ref{S-sec:minwage} & series\\
\multicolumn{4}{l}{\emph{Observed behaviour (inputs not set by a single policy)}}\\
$g(t)$ & yearly capital gain of equity minus that of housing & data \cite{jorda2019} & series\\
$L(t)$ & share of labour in national income & data \cite{wid2025} & 0.61--0.81\\
$\beta_h(t)$ & household wealth over national income & data \cite{wid2025} & 1.8--7.1\\
--- & shares of total wages: top 1\%, top 10\%, poorer half & data \cite{wid2025} & series\\
$s_G(t)$ & saving rate of each wealth group & data \cite{saez2016,garbinti2021} & SM Fig.~\ref{S-fig:saving}\\
\multicolumn{4}{l}{\emph{Fixed assumptions (chosen, then tested)}}\\
$\beta_i$ & risk aversion: share of wealth never put at stake & literature \cite{iglesias2004} & uniform in [0, 1]\\
--- & Pareto exponent inside the top 1\% in 1913 & literature \cite{klass2006,vermeulen2018} & 1.5\\
--- & yearly fraction of agents changing wage rank & assumption & 0.05\\
--- & Pareto exponent of wages inside the top 1\% & assumption & 2.5\\
$f_{\max}$ & upper limit of the protection & keeps $p\le1$ & 0.5\\
$N$ & number of agents per country & numerical & $10^4$\\
\multicolumn{4}{l}{\emph{Fitted: transmission (how policy acts)}}\\
$a$ & baseline social protection, without top taxes & fit & 0.24 [0.08, 0.34]\\
$b_y$ & protection added per unit of top income tax rate & fit & 0.15 [0.01, 0.34]\\
\multicolumn{4}{l}{\emph{Fitted: properties of the economy (change only with institutions)}}\\
$\nu$ & trading frequency: deals per agent per year & fit & 1.5 [1.0, 3.9]\\
$\alpha$ & pass-through of asset-price gains to households & fit & 0.18 [0.02, 0.47]\\
$k_s$ & wealth at which half of a portfolio is equity & fit & 0.93 [0.23, 7.4]$^\dagger$\\
$\kappa_{US}$ & borrowing limit, United States & fit & 0.18 [0.03, 0.42]\\
$\kappa_{FR}$ & borrowing limit, France & fit & 0.13 [0.01, 0.33]\\
\multicolumn{4}{l}{\emph{Fitted: correction of the data}}\\
$\varphi$ & fraction of the measured saving rates used & fit & 0.39 [0.05, 0.88]\\
\end{tabular}
\end{ruledtabular}
\raggedright\footnotesize $^\dagger$ Weakly determined: the data fix only an
order of magnitude.
\end{table*}

\section{Data and inference}
\label{sec:data}

\paragraph{What we fit.} We fit three numbers per country and year: the share
of total net wealth owned by the richest 1\% of adults, by the richest 10\%,
and by the poorer half. We use the United States and France, from 1913 to
2020. The data come from the World Inequality Database (WID) \cite{wid2025}.
They combine tax records, national accounts and surveys
\cite{piketty2003,saez2016,garbinti2021}.

\paragraph{What drives the model.} Top income tax rates are those compiled by
Piketty \cite{piketty2014}. They end in 2013; we keep them constant
afterwards, which is close to what happened. Asset prices come from the
Jord\`a--Schularick--Taylor database \cite{jorda2017,jorda2019}. The labour
share, the wealth-to-income ratio and the shares of wages come from WID
\cite{wid2025}. Where a wage series starts late, we extend its first value
back. Sources and
processing, and the tax and saving series, are in SM Sec.~\ref{S-sec:data}.

\paragraph{Initial state.} We start each country from its observed 1913
distribution. The model first runs for 2000 Monte Carlo steps with the
inputs of 1913, so that each agent's position becomes consistent with its
risk aversion. Then wealth values are reassigned, keeping each agent's rank,
to match the 1913 shares exactly, with the shape inside each group given in
Sec.~\ref{sec:fixed}. Wealth and prudence are therefore correlated at the
start; permuting the prudence among agents changes neither the fit, nor the
alternative histories, nor the relaxation times (SM Sec.~\ref{S-sec:times}).

\paragraph{Fitting.} We use approximate Bayesian computation (ABC)
\cite{beaumont2009,toni2009}. The idea is simple. Draw parameters from broad
uniform ranges, simulate the century, and keep the parameters whose
simulations are close to the data. We measure closeness by the root-mean-square difference of the three
shares over all years, in fractions (a distance of 0.05 is an average error
of 5 points). The kept parameter sets form the \emph{posterior} distribution:
it says which values are compatible with the data, and how compatible. An
iterative version of the method (sequential Monte Carlo) makes the search
efficient (SM Sec.~\ref{S-sec:inference}).

\paragraph{What fixes each parameter.} Each fitted parameter acts mainly
on a different feature of the data. The total protection,
$a+b_y\tau_y$, sets the level of the shares; its split into a baseline and a
tax-driven part comes from how the shares respond when tax rates move, and
it is the least precise: the two coefficients trade off against each other
(SM Secs.~\ref{S-sec:bysign} and \ref{S-sec:ident}). The trading frequency $\nu$ is fixed by the speed of
the responses, and only periods in which the inputs change a lot can fix it.
The pass-through $\alpha$ and the threshold $k_s$ are fixed by how top shares
follow stock-market booms and busts. The borrowing limits are fixed by how
low the share of the poorer half falls. The saving factor $\varphi$ is fixed
by the overall pace of accumulation, above all in France
(Sec.~\ref{sec:fit}). On synthetic data from the final model, the method recovers all
true values within their ranges, also when the truth sits at different points
of the trade-off between $a$ and $b_y$; the predicted effect of the top tax
rate follows the truth, pulled towards the middle of its range (SM
Sec.~\ref{S-sec:ident}).

\paragraph{Software.} The simulation, inference and analysis code was written
with the assistance of an AI tool, under the author's direction, and checked
with numerical tests (SM Secs.~\ref{S-sec:checks} and \ref{S-sec:code}; see
AI Use Disclosure). The code, the processed data and the posterior samples are
openly available \cite{rivas2026code}.

\paragraph{How close is close enough.} The model cannot match the data
exactly, and its errors persist for decades: a year that is too high is
usually followed by another year that is too high. So the 648 data points
carry much less information than their number suggests. From the persistence
of the errors we estimate that they hold only about 25 independent
observations. Distances closer to the best one than this allows cannot be
told apart, and we stop the fit at that level (SM Sec.~\ref{S-sec:inference}).
This stopping rule rests on an approximate count of the independent
information, and the fitted ranges are conditional on the model, the priors
and this tolerance.
For the same reason, differences of less than about 0.002 between the
distances of two models are not meaningful. A tighter tolerance would
narrow the fitted ranges, but it would claim more precision than the data
hold.

\paragraph{Three kinds of uncertainty.} We keep them apart. The first is the
spread of the fitted parameters: it gives the bands and intervals in all
figures and tables. The second is the randomness and the finite size of a
single run, which are small with $10^4$ agents (Sec.~\ref{sec:fit}). The third is the persistent
error of the model itself, estimated from the residuals series by series; we
add it only where stated (SM Sec.~\ref{S-sec:inference}), and the resulting
bands are marginal, not a joint region for all shares.

\section{Results}

We first ask which ingredients the data need, and whether the final model
follows a century of history. Only then do we use it as a laboratory: to
test trickle-down, to rank what concentrated wealth, to measure how fast
policy acts and to predict decades it has not seen. We end with the very
top, where the model fails in an instructive way.

\subsection{Which ingredients the data need}
\label{sec:ingredients}

We built the model by adding and removing one ingredient at a time, and
fitting each version. Table~\ref{tab:ablation} summarizes the outcome. The
history of all versions is in SM Sec.~\ref{S-sec:versions}.

\begin{table}
\caption{\label{tab:ablation}Distance between model and data for the final
model and its variants (mean over 200--800 simulations with fitted
parameters). $k$: number of fitted parameters. Differences below about 0.002
are not meaningful. $^\ast$Variants of an earlier version with rough US saving
rates and 11 fitted parameters, whose full model gives 0.0494; we report the
change with respect to it, and $k$ counts the parameters of that version.}
\begin{ruledtabular}
\begin{tabular}{p{0.66\columnwidth}cc}
Model & $k$ & distance\\
\hline
\textbf{final model} & 8 & \textbf{0.0473}\\
\quad with a separate $\varphi$ for each country & 9 & 0.0464\\
\quad plus an advantage of the rich in deals & 11 & 0.0478\\
\quad plus the advantage and a minimum-wage protection & 12 & 0.0482\\
\quad plus the advantage, death and inheritance & 12 & 0.0518\\
\quad with the measured saving rates ($\varphi=1$) & 7 & 0.0549\\
\hline
\multicolumn{3}{l}{\emph{Removing an ingredient}$^\ast$}\\
\quad without asset prices & 8 & $+0.0050$\\
\quad same saving rate for every group & 11 & $+0.0033$\\
\quad without the income tax & 10 & $+0.0027$\\
\quad same wage for everybody & 11 & $+0.0017$\\
\end{tabular}
\end{ruledtabular}
\end{table}

Four results stand out. First, \emph{asset prices and the differences in
saving between groups are the two ingredients the data need most}. Removing
either one worsens the fit clearly. Removing the income tax worsens it too,
but only slightly above the limit of what the data can tell (see
Sec.~\ref{sec:data}). Its sign follows the economic reading that top taxes
protect the poor; the wealth shares favour it on their own
(Sec.~\ref{sec:trickle}). The spread of wages matters little.

Second, \emph{the advantage of the rich in each deal is not needed}. This
term is a standard ingredient of exchange models
\cite{boghosian2017,li2019}. Here it adds three parameters and no
improvement. Once the model knows how much each group saves and how asset
prices moved, the concentrating force is there.

Third, \emph{a simple version of death and inheritance does not improve
the fit}. In it, agents die at the observed adult mortality, and their
wealth is split among their children, at the observed fertility. We
expected it to dilute large fortunes. It did not. This does not mean that
inheritance is unimportant: marriage, inheritance taxes and the
concentration of bequests are not in this version (SM
Sec.~\ref{S-sec:versions}).

Fourth, \emph{the model uses only part of the measured saving}: about two
fifths of it (Table~\ref{tab:params}). Forcing the full rates worsens the
fit, mostly in France. We return to this below.

\subsection{The fit}
\label{sec:fit}

\begin{figure*}
\includegraphics[width=\textwidth]{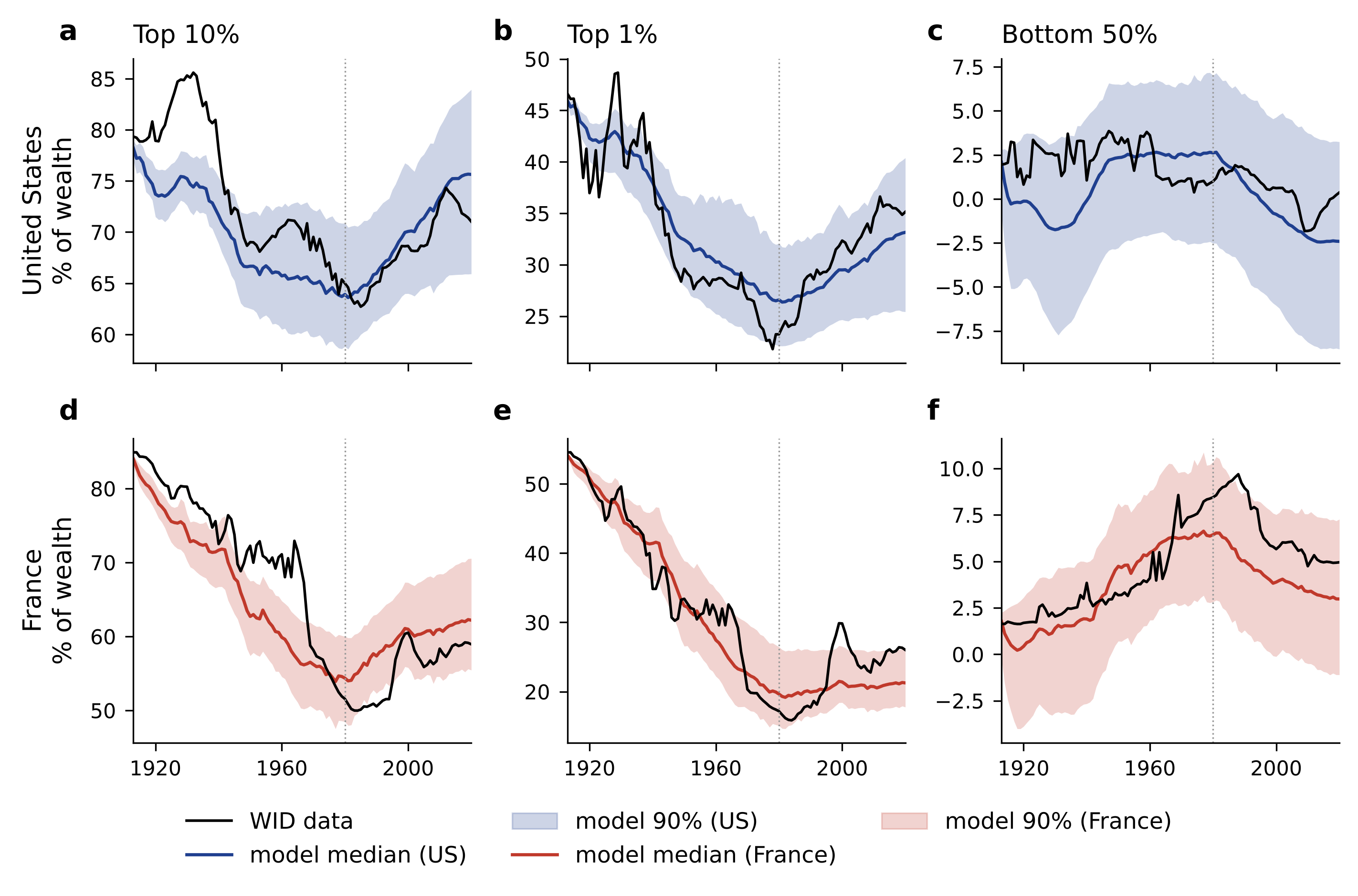}
\caption{\label{fig:pred}A century of wealth concentration and the calibrated
model. Wealth shares of the top 10\%, the top 1\% and the poorer half in the
United States (top) and France (bottom). Black: data \cite{wid2025}. Line and
band: median and 90\% range of the final model over 800 runs, four for each of
200 parameter sets drawn from the posterior, each started from the observed
1913 distribution and given the observed inputs; these are the runs of the
validation (SM Sec.~\ref{S-sec:inference}). The band shows only the model's own spread; adding the
persistent model error widens it (SM Sec.~\ref{S-sec:inference}). The dotted
line marks 1980. Plotted with code written with AI assistance (see AI Use
Disclosure).}
\end{figure*}

Figure~\ref{fig:pred} compares the final model with the data. This is the
central test of the paper: before asking what would have happened under
other policies, the model must follow what did happen. It follows the main
features of a century. In the United States, top shares fall until about
1980 and rise afterwards, drawing a U. In France they fall for longer and
recover only in part. And the US poorer half slides toward owning nothing.
The band of the model contains the data most of the time for the top 1\%
and the poorer half, and less often for the French top 10\%.

A separate trend line for each series fits the data about as well, with
more numbers (SM Sec.~\ref{S-sec:inference}). Unlike it, the model starts
from 1913 alone and can say what would have happened under another policy.

The model fails in two places. It misses the top 10\% in some decades: in
the United States between 1925 and 1945, in France between 1970 and 2000.
And in both countries it puts too much wealth in the group between the top
1\% and the top 10\%. These errors last for decades. They point to missing
ingredients, not to noise.

\paragraph{How many agents?} The fit uses $N=10^4$ agents per country. With
so few agents the top 1\% share comes out slightly lower than with many,
by up to a couple of points in 2020. This bias is smaller than the spread
due to the fitted parameters, though the fitted values of the parameters
that concentrate wealth may absorb part of it. It cancels in the
alternative histories,
which compare two runs with the same random numbers: their results do not
change when we use thirty times more agents (SM Sec.~\ref{S-sec:checks}).
Only the richest 0.01\% need many more agents, and we use a million for them
(Sec.~\ref{sec:top}).

The fitted ranges are wide, as expected with so little independent
information (Table~\ref{tab:params}). The robust facts are few. The level
of protection is fixed; how it changes with the tax rate is not (see
Sec.~\ref{sec:trickle}). Agents make one to four deals per year. About a
fifth of the observed equity gains reach household portfolios. And the
United States needs some capacity to borrow.

\paragraph{Why only part of the measured saving?} The measured rates, summed
over all groups, are close to the household saving of the national accounts
(SM Sec.~\ref{S-sec:phi}). Nor is the advantage of the rich in the deals
competing with saving: without it the fitted factor does not change. The
answer is in France. With a separate factor for each country, the US factor
is compatible with 1, and the French one stays well below. The US rates are
measured since 1917; the French rates before 1970 are our extension. The
most likely reason is therefore that the French rates before 1970 were lower
than in 1970--1984. Separate factors improve the fit only slightly
(Table~\ref{tab:ablation}), so we keep the simpler model. But the policy
conclusions depend on this factor, and we state how (Sec.~\ref{sec:routes}).

\paragraph{Are inputs and targets independent?} Not fully. The saving rates
are computed from the change of each group's wealth, net of price effects
\cite{saez2016,garbinti2021}, and wealth shares are our targets. Two
features limit the overlap. The model uses rates, not wealth changes: each
rate multiplies the income the model itself generates, for the agents the
model itself places in each group. And the data do not ask the model to
replay the measured accumulation: they want only part of it, and the fit is
worse with all of it. Nor do our conclusions hinge on how much of it is
used: with the full measured rates, every alternative history keeps its
direction (Sec.~\ref{sec:routes}). Still, part of the success of the model after 1980
comes through the saving input, and the out-of-sample tests use the observed
saving after the cutoff. A fully independent test needs saving measured
from flows, as in household surveys or national accounts.

\subsection{Wealth does not trickle down}
\label{sec:trickle}

\begin{figure}
\includegraphics[width=\columnwidth]{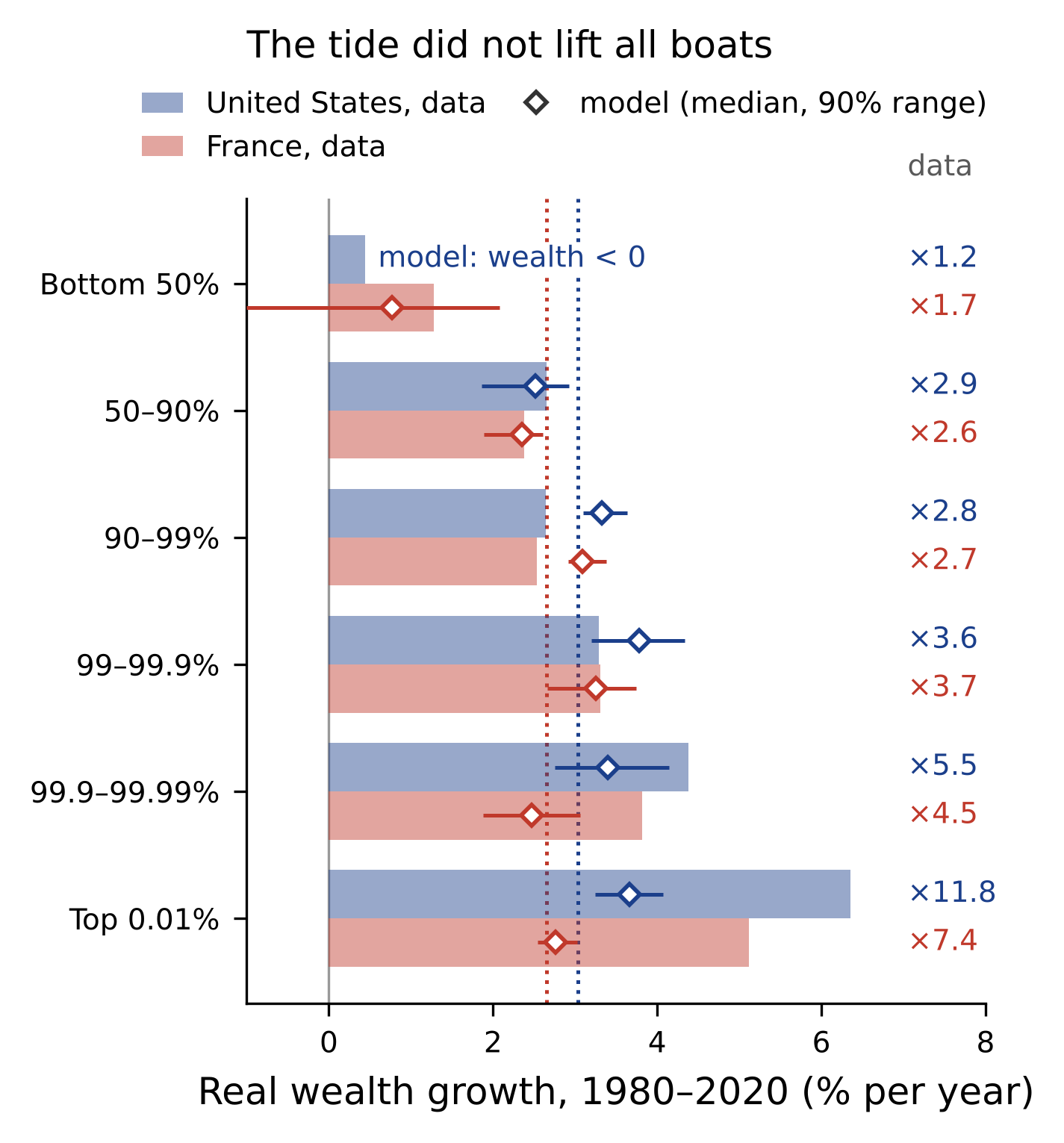}
\caption{\label{fig:tide}Growth of real wealth per adult between 1980 and
2020, by wealth group. Bars: data, average yearly growth at constant prices
\cite{wid2025}; numbers on the right: total growth factor in the data;
dotted lines: growth of the average wealth of each country. Diamonds: model,
median and 90\% range over parameter sets. The model growth of a group is the
observed growth of average wealth times the ratio of its model shares in 2020
and 1980. The three lower groups use the final model; the three top groups
use the tail-calibrated model of Sec.~\ref{sec:top}. For the US poorer half
the model share becomes negative in most parameter sets, so no growth rate
is shown. Groups between nested top groups are obtained from their averages.
Plotted with code written with AI assistance (see AI Use Disclosure).}
\end{figure}

\paragraph{What the data show.} Shares can hide what happens in money. If
everybody's wealth doubled, all shares would stay the same. So we first look
at the growth of real wealth per adult in each group, directly in the data
(Fig.~\ref{fig:tide}). Between 1980 and 2020 the average wealth per adult
roughly tripled in both countries. But the growth was not shared: the
richer the group, the faster its wealth grew. In the United States the
poorer half gained 19\% in forty years. The richest 0.01\% multiplied their
wealth by twelve. France shows the same ordering, less steep. The tide rose.
It did not lift all boats.

The model was fitted on shares, not on these growth rates. Yet it gives the
same ordering, from the poorer half up to the top 1\% (diamonds in
Fig.~\ref{fig:tide}). For the three top groups we use the tail-calibrated
model of Sec.~\ref{sec:top}, because with $10^4$ agents the top 0.01\% is a
single agent. The model goes too far for the US poorer half, whose net
wealth becomes negative in most parameter sets. And it misses the extra
growth of the richest 0.1\% and 0.01\%, which grow in the model no faster
than the top 1\%: the model underestimates how much growth concentrated at
the very top. The reason is that, inside the top 1\%, no ingredient favours
the richest. The top 1\% has a single saving rate, and the equity share
$s_i$ is already close to 1 for all of them, so revaluation raises them in nearly
the same proportion. In Norwegian tax records, returns rise with wealth all
the way to the top \cite{fagereng2020}; the model has no such term. We return to
this in Sec.~\ref{sec:top}.

\paragraph{What the model shows.} The data alone cannot say what would have
happened with other taxes. The model can. For each fitted parameter set we run
history twice: once as it was, and once with one input changed. Both runs use
the same random numbers, so the difference isolates the change. Economists
call such alternative histories \emph{counterfactuals}. Ours are partial:
saving rates, wages and asset prices stay at their observed values. If lower
taxes changed how much the rich save, or how asset prices moved, the model
would not see it.

The trickle-down claim predicts that lower taxes at the top should, in time,
benefit those below. In the model they do not (Fig.~\ref{fig:cf}). Had the
United States kept its 1980 top income tax rate, its poorer half would own
about two more points of total wealth in 2020, a large gain for a group that
owns almost nothing. The top 1\% would own less, although here the range of
the model reaches zero. France gives the mirror test. Had it cut its top
rate like the United States, its poorer half would own about one point
less, and its top 1\% more.

Three limits must be stated clearly. The first is the scope of the test. In
the model, growth is an input: lower taxes cannot raise it. The model
therefore tests the redistribution channel of trickle-down, not the growth
channel. The same limit applies to Fig.~\ref{fig:tide}: one may argue that,
without the tax cuts, the tide would have risen less for everybody. Direct
evidence does not support this argument. Across 18 OECD countries and fifty
years, major tax cuts for the rich raised the income share of the top 1\%
and had no significant effect on growth or unemployment \cite{hope2022};
redistribution has rarely hurt growth \cite{ostry2014}.

The second limit concerns the mechanism. In the model, the top tax rate acts
through the protection of the poorer side in each deal, and that link is an
assumption. The top marginal rate is an indicator: it moved together with progressive taxation, transfers and
labour institutions. So $b_y$ measures an effective coupling between a
fiscal indicator and protection in trades, not a proven microscopic
mechanism.

The third limit is the sign. We take $b_y\ge0$: higher top taxes do not
weaken the protection of the poor. This is the economic reading of a
progressive fiscal regime, and the evidence cited above supports it; a
negative coupling would mean that taxing the top harms those at the bottom.
The wealth shares alone favour this sign but cannot decide it. A fit that
also allows $b_y<0$ is just as good and puts about 70\% of its weight on
$b_y>0$ (SM Sec.~\ref{S-sec:bysign}): the data fix the level of protection
much better than its change with the tax rate, because $a$ and $b_y$ trade
off against each other. So the model does not test the sign of the tax
effect, and our statements about taxes rest on that reading.

The paper itself gives three pieces of support for it. First, at the very
top, measured effective tax rates, with no fitted parameter, reproduce the
mid-century compression of the richest 0.01\%, a share not used in the fit
(Sec.~\ref{sec:top}, Fig.~\ref{fig:top}b): taxes as paid deconcentrate
wealth. Second, the timing: in the United States a fall of the top rate is
followed by a rise of the top 1\% share within about a decade, in the data as
in the model (Sec.~\ref{sec:times}). Third, France is not a counterexample.
Its statutory top rate stayed high after 1980, yet its very top grew; but
the largest French fortunes pay far less than that rate, because their
income stays inside holding companies (Sec.~\ref{sec:discussion}). What
matters is the tax actually paid.

\subsection{What concentrated wealth}
\label{sec:routes}

\begin{figure*}
\includegraphics[width=\textwidth]{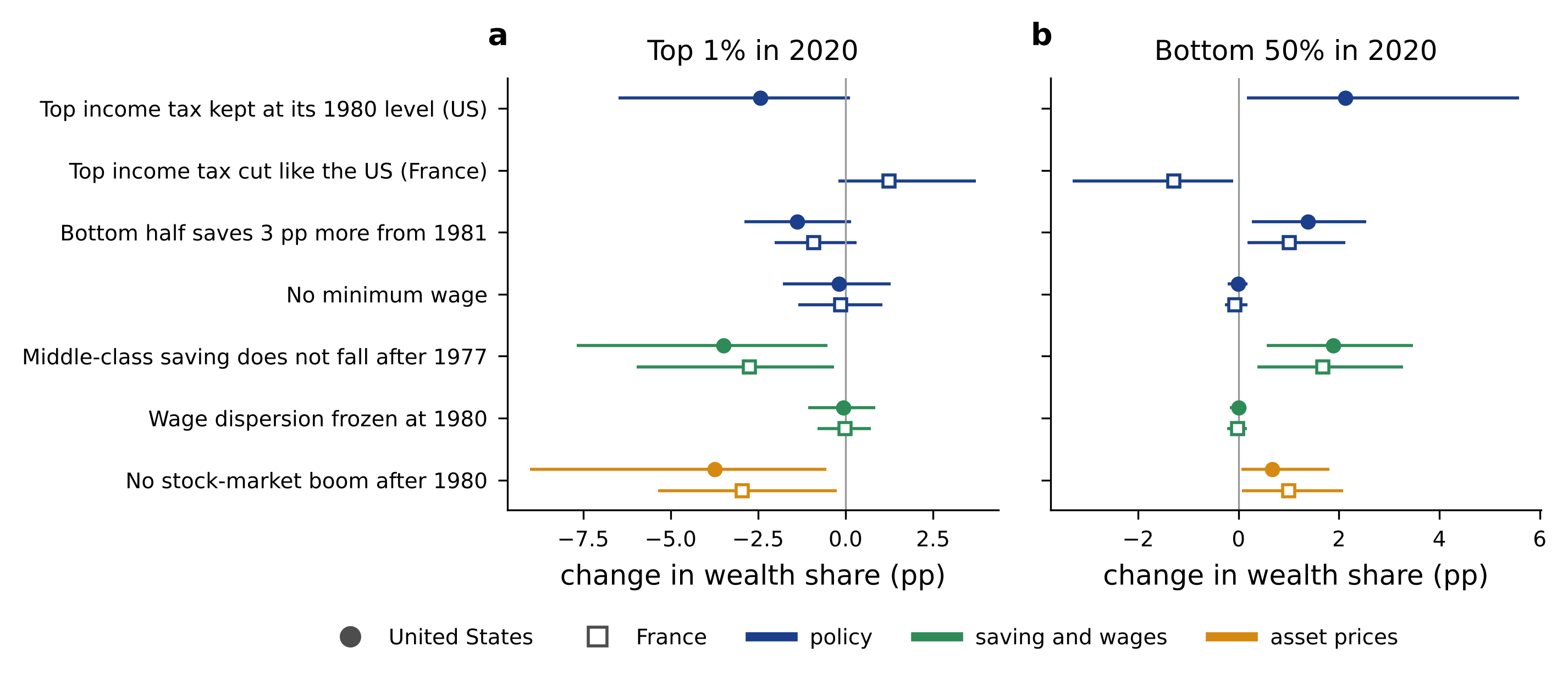}
\caption{\label{fig:cf}Alternative histories: change in the 2020 wealth share
of (a) the top 1\% and (b) the poorer half when one input is changed (final
model). Points: median over 200 parameter sets; bars: 90\% range. Circles:
United States; squares: France. Colours: policy instruments, saving and
wages, asset prices. Results for the middle 40\% and the top 10--1\% are in
SM Sec.~\ref{S-sec:cf}. Plotted with code written with AI assistance (see AI
Use Disclosure).}
\end{figure*}

The same method ranks the other forces. Figure~\ref{fig:cf} shows how each
alternative history changes the wealth of the top 1\% and of the poorer half
in 2020.

\paragraph{Saving.} The poorer half and the middle class saved much less
after 1980 (SM Fig.~\ref{S-fig:saving}). Had they kept saving as in the late
1970s, the top 10\% would own about five points less in both countries, and
the poorer half about two points more.

\paragraph{Asset prices.} Without the stock-market boom after 1980, the top
1\% would own a few points less, and the middle class about as much more.
Over the whole century the two countries differ. Switching revaluation off
since 1913 lowers the US top 1\% share, but \emph{raises} the French one. In
France, housing outperformed equity for much of the century, and
revaluation favoured the middle class.

Taxes, saving and asset prices have effects of similar size on the US top
1\%: a few points each. Taxes are the only one that policy sets directly.
But saving can also be a policy target. If the poorer half had saved a
little more of its income since 1981, three points more, its share of total
wealth would be more than a point higher in the United States.

The ranking depends on how much of the measured saving the model uses. With
the full rates, the fall of middle-class saving becomes by far the largest
effect, about four times that of the tax rate (SM Sec.~\ref{S-sec:phi}). The
direction of every effect is the same.

\paragraph{What lies behind the fall of saving.} The saving rates are
measured from the change in each group's wealth, net of price effects
\cite{saez2016,garbinti2021}. Interest paid on household debt therefore
already appears in them: it lowers the measured saving of the borrowers and
raises that of the lenders. Since 1980 the saving of the top 1\% has
largely financed the borrowing of the bottom 90\% \cite{mian2020}. Part of
the fall of middle-class saving is thus a flow from the middle to the top.
Adding the interest flow on top of the measured rates counts it twice: in a
local test it raises the US top 1\% share by several points and worsens the
fit. Separating the two flows needs saving measured before interest, and
the other side of debt: leveraged housing, which made the middle class gain
in housing booms \cite{kuhn2020}.

\paragraph{How sure are these results?} The bars of Fig.~\ref{fig:cf} are
wide. They come from the spread of the fitted parameters, not from the
number of agents: the data fix the direction of each effect better than its
size. Two statements hold for nearly all parameter sets. The stock-market
boom and the fall of middle-class saving raised the top 1\% share. And
wages, through the minimum wage or their spread, did not change wealth. The
tax effect takes its sign from the economic reading above; its size is
uncertain (SM Sec.~\ref{S-sec:cf}).

\paragraph{Wages and the minimum wage.} We also used the minimum wage,
relative to the median wage, as a policy input (SM Sec.~\ref{S-sec:minwage}).
A higher minimum wage raises the share of wages of the poorer half, as
observed in both countries. Its effect on wealth is zero within the noise in
every scenario we tried, and so is freezing the spread of wages at its 1980
level. The reason is arithmetic: the poorer half saves almost nothing, so
more income is spent, not accumulated. This null result rests on saving
rates that are fixed for each group; a policy that let the poorer half save
more would act on wealth as strongly as the tax rate does (SM
Fig.~\ref{S-fig:levers}). The minimum wage protects income and living
standards, which the model does not measure; by itself, it does not build
wealth.

\subsection{How fast policy acts}
\label{sec:times}

\begin{figure*}
\includegraphics[width=\textwidth]{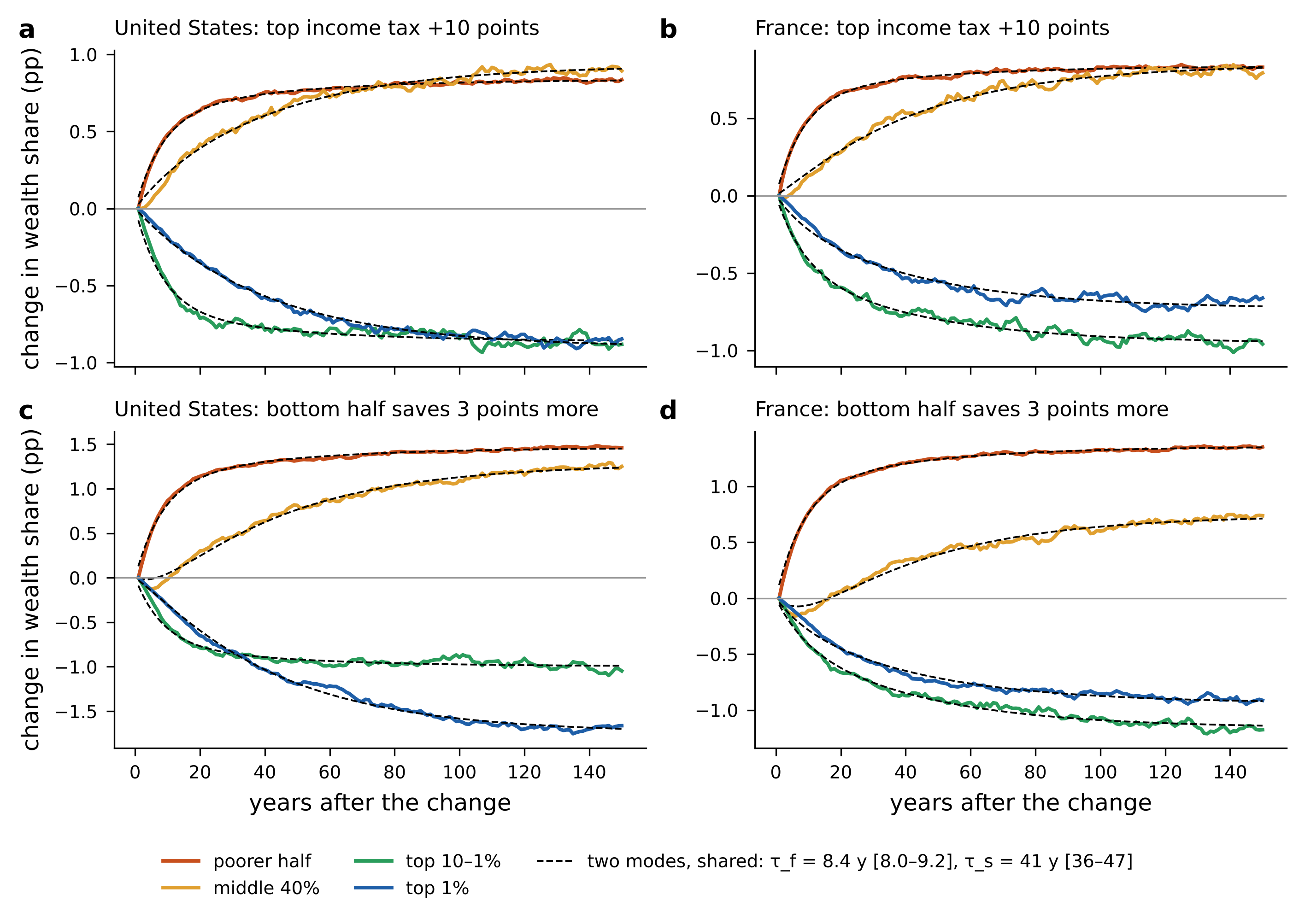}
\caption{\label{fig:times}Relaxation after a permanent change of policy,
starting from 1980 with all inputs frozen and neutral asset prices ($g=0$)
(final model, 200 parameter sets, $10^4$ agents). Coloured lines: mean
change of the wealth share of each group. Dashed lines: one fit with two
exponential modes for all four panels,
$\Delta_G(t)=A_G\,(1-e^{-t/\tau_f})+B_G\,(1-e^{-t/\tau_s})$; the two times
are shared by all groups, countries and policies, the amplitudes are free.
Brackets: 90\% range of the times from a bootstrap over parameter sets. (a,
b) Top income tax rate raised by 10 points. (c, d) Saving rate of the poorer
half raised by 3 points. Plotted with code written with AI assistance (see
AI Use Disclosure).}
\end{figure*}

To measure response times we start from the state of 1980, hold all inputs
fixed, and change one policy permanently: a rise of the top tax rate, or a
rise of the saving of the poorer half. We follow the difference with a run
without the change, for 150 years. Figure~\ref{fig:times} shows the result.

\paragraph{Two modes.} Policy acts at two speeds. Every response in
Fig.~\ref{fig:times} is the sum of two exponential modes, with the same two
times for all four groups, and the fit leaves almost nothing unexplained.
One pair of times fits all four panels, both countries and both policies
well:
$\tau_f\approx8$ years and $\tau_s\approx41$ years (SM Sec.~\ref{S-sec:times}).
The times belong to the dynamics; the policy only sets how much each mode
is excited. Although only three group shares are independent, the projected
dynamics of many agents could contain many relaxation times. We find that
two dominant modes account for the responses: a third one does not improve
the fit appreciably, and one mode alone fits much worse. The amplitudes of
each mode add up to zero, so each mode is a transfer of wealth between
groups. In the fast mode, wealth moves between the poorer half and the top
10--1\%; in the slow mode, between the middle 40\% and the top 1\%. A tax rise
thus helps the poorer half within a decade, mostly at the expense of the top
10--1\%; the middle class gains, and the top 1\% loses, over a generation.

Two caveats frame this result. First, the two countries share every
parameter except the borrowing limit, so their times could agree by construction. We
tested this by giving each country its own base protection. The data do not
separate the two, and the fit does not improve. The fast time is unchanged;
the slow one stays a generation in both countries, though France then
relaxes somewhat faster than the United States (SM
Sec.~\ref{S-sec:times}). The two modes are thus a property of the dynamics,
and the fast time is common to both countries; the exact length of the slow
one may differ. Second, these are relaxation times of the model around the
states of 1980, not constants measured directly in the data. Within these
limits the result is robust.
Halving or doubling the perturbations scales the response in proportion
and leaves the two times unchanged: the modes describe a linear response.
Nor do the times depend on the correlation between wealth and prudence that
the initial state carries (SM Sec.~\ref{S-sec:times}). Half-way times for
each group, and for more policies, are in the same section.

What sets the two times? Not simply the ratio of each group's wealth to its
income. The top 10--1\% own a large stock compared with their income, more than
the middle 40\%, yet they belong to the fast mode. The pairing of groups
points rather to the structure of the exchanges, and both times shorten when
agents trade more often. A plausible picture follows from the Yard-Sale rule:
the amount in a deal is set by the poorer partner. For an agent of the top
1\%, any single deal moves a tiny fraction of its wealth, so its stock
changes only slowly, and mostly through the many deals with the large middle
class. For an agent of the top 10--1\%, deals with the poorer half move a
larger fraction, and the exchange is faster. A mean-field description of the
exchanges should turn this picture into the two times; we leave it for
future work. For policy the lesson is
already clear. A measure aimed at the poorer half can show results within a
decade. A measure aimed at concentration at the top takes a generation.

The responses are symmetric: raising or lowering the tax rate gives changes
of the same size. In the long run they are small in points, but large
compared with the little that the poorer half owns.

Temporary policies fade. A tax rise that lasts ten years reaches its largest
effect when it ends, and the effect is gone within a few decades. Asset-price
shocks are the opposite. One year of high stock returns raises the US top
1\% share, and half of that rise is still there a century later.

The timing agrees with the data in the United States. A fall of the top tax
rate is followed by a rise of the top 1\% share within about a decade, both
in the data and in the model. In France the model responds faster than the
data (SM Sec.~\ref{S-sec:times}).

\subsection{Predicting what the model has not seen}
\label{sec:oos}

A good fit does not prove that a model can predict. We refitted the model on
the data up to a cutoff year and asked it to predict the rest, given the
observed inputs but not the wealth shares (SM Sec.~\ref{S-sec:oos}). This is
a \emph{conditional} prediction: what inequality would be, given a path of
policy and markets. It is the question a policy maker asks. With data up to
1990, the model predicts the US top 1\% share over the next thirty years
three times better than assuming no change, and the French one twice as
well. But it does no better than that benchmark for the rest of the
distribution, and it overpredicts the rise of the US top 10\%. The harder
test stops in 1970, before the turn, and fails: the model predicts a rise of
the top 10\% share far larger than observed. The pandemic gives a last test.
In 2021 the share of the US poorer half doubled. The model predicts no
change: the gain came from public transfers and saving during the
lockdowns, which the model does not contain (SM Sec.~\ref{S-sec:pandemic}).

\subsection{The very top}
\label{sec:top}

The model is fitted to three shares, but it produces a whole distribution,
and in 2020 it agrees with the WID
percentiles above the mean, with a power-law tail over two decades of wealth
(SM Sec.~\ref{S-sec:shape}). Its body is not exponential, and neither is that
of the data; observed Lorenz and Pareto curves have been described instead
by a Rayleigh--Jeans distribution with a large condensate at low wealth
\cite{frahm2026jsp,frahm2026world}. The model, however, puts too many adults
in debt, especially in France.

\begin{figure*}
\includegraphics[width=\textwidth]{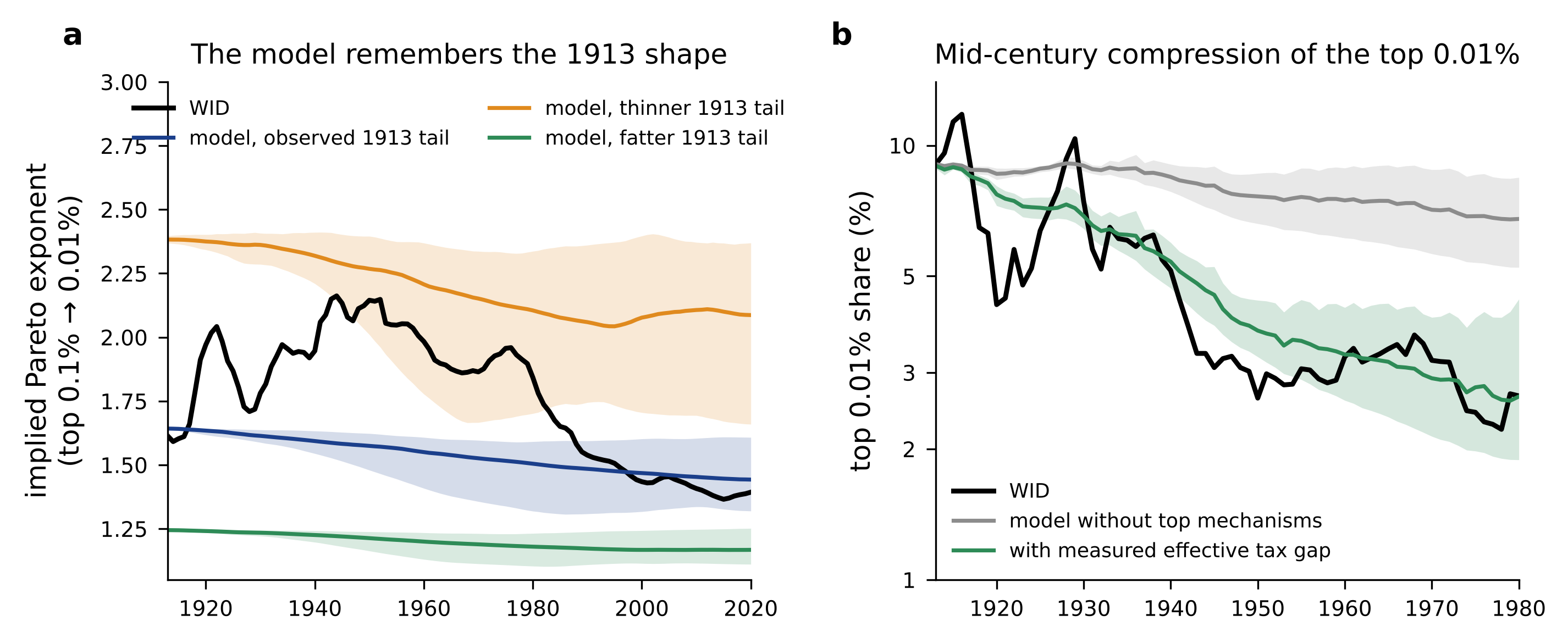}
\caption{\label{fig:top}The very top, United States. (a) Pareto exponent
implied by the top 0.1\% and 0.01\% shares (5-year averages). Black: data.
Colours: tail-calibrated model started from the observed 1913 tail, from a
thinner one and from a fatter one, with the same parameter sets and random
numbers (20 sets, $2\times10^5$ agents; line: median, band: 90\% range). (b)
Top 0.01\% share, 1913--1980, not used in the fit. Grey: tail-calibrated
model. Green: the same model with the measured effective tax gap of the top
0.01\% charged on top wealth (40 parameter sets, $10^6$ agents). Plotted
with code written with AI assistance (see AI Use Disclosure).}
\end{figure*}

The richest 0.1\% and 0.01\% deserve a separate look. They hold a large part
of all wealth: in 2020 the richest 0.01\% of Americans, about 25\,000 adults,
owned 9\% of it \cite{wid2025}. And their shares moved more than that of the
top 1\%: the higher the group, the deeper its fall before 1980 and the
steeper its rise afterwards. In the language of physics, the \emph{shape}
of the top tail changed, not only its weight. We measure the shape by the
Pareto exponent implied by the shares of the top 0.1\% and 0.01\%: a smaller
exponent means a fatter tail. In the US data the tail thinned until about
1950 and became much fatter after 1980 (Fig.~\ref{fig:top}a).

To study the top we refitted the model adding the top 0.1\% share as a fourth
target. The fit is as good as before (SM Sec.~\ref{S-sec:top}). We simulate
a million agents per country, so that the top 0.01\% contains a hundred
agents. The shares of the top 0.01\% and 0.001\% are not used in the fit:
they are a test.

\paragraph{The top keeps the memory of 1913.} Figure~\ref{fig:top}a shows a
simple experiment. We run the same parameter sets, with the same random
numbers, from three different 1913 tails: the observed one, a thinner one
and a fatter one. The rest of the distribution is the same. If the model
forgot its starting point, the three runs would converge. They do not: in
most parameter sets the difference between them does not even halve within
the century. The data, by contrast, changed the shape of the tail within
twenty years. The model has the right ingredients to change the
\emph{weight} of the top, but not to change its \emph{shape} at the observed
speed. History is stored at the top: what the very rich owned in 1913 still
shapes the model in 2020.

\paragraph{Taxes as paid compress the top.} What the very rich pay is not the
statutory rate. Saez and Zucman measured the effective rate, all taxes
included, by income group since 1913 \cite{saezzucman2019}. Around 1950 the
top 0.01\% paid far more than the average taxpayer; after 2010, hardly more.
The statutory top rate, which our main model uses, has no channel to the
very top. We tried a version in which the top pays this measured gap on the
return of its wealth, with no free parameter. It reproduces the compression
of the top 0.01\% before 1980 (Fig.~\ref{fig:top}b, green), which the model
without the gap misses by far (grey). This comes at a cost. Applied in full,
the same gap pulls down the whole top 1\%, and the error on the US top 1\%
before 1984 doubles. Left free, the fit charges less than half of the gap,
and the compression disappears. The measured effective rates explain the
very top, but they cannot be applied unchanged to the whole top 1\%.

\paragraph{What is missing after 1980.} Lower effective taxes after 1980 only
stop the decline of the top; they do not make it grow three times faster
than the top 1\%. We tested an extra return that grows with the size of the
fortune. It reproduces the ordering of the data: the richer the group, the
faster it grows. But it is unstable. In about a third of the parameter sets
the richest 0.01\% end up with a large part of all wealth by 2020; in the
others the growth falls short (SM Sec.~\ref{S-sec:top}). A return that grows
with wealth feeds on itself, and the data do not fix its size precisely
enough to stop it at the right point.

The data on the largest fortunes point to another ingredient. On the Forbes
list of the 400 richest Americans, individual wealth changes by about a
quarter each year, up or down, with no memory from one year to the next
\cite{gomez2023}. Large fortunes are concentrated in one or a few firms, and
they rise and fall with them. Half of the rise of the top 400 share since
1983 comes from new fortunes overtaking old ones \cite{gomez2023}. In an
exploratory test, giving the top of the model this measured volatility,
without fitting it, makes the shape mobile: half of the difference between
two starting tails is erased in about twenty years (SM Sec.~\ref{S-sec:top}).
Getting the timing of the changes right needs more work, and we leave it for
future study.

\section{Discussion}
\label{sec:discussion}

\paragraph{The threshold of saving.} A change of income turns into wealth
only at the rate at which it is saved, and our saving rates are fixed for
each group. In reality, saving depends on income. Below what is needed to live,
nobody saves; above it, only part of the margin is saved, because other
consumption grows with income too \cite{frank2014}. A minimum wage or a
transfer that lifts a household above this threshold may unlock saving, and
the model cannot show it. The pandemic illustrates the point: when transfers
were large, the wealth of the US poorer half doubled in a year. Modelling the
threshold, with the poverty lines as data, is the natural next step. Agent
models with social classes, wages and consumption already exist
\cite{wright2005,borba2025,borba2026}; they can be calibrated in the same
way.

\paragraph{How far can the model predict?} The errors of the model are a few
points, and they last for decades. Given the observed inputs, it reproduces
the top 1\% share thirty years ahead, but not the middle of the distribution,
and not from 1970. This is a conditional prediction: the observed saving
rates after the cutoff carry part of the information on the later shares. It is a tool to
compare policies and size their effects, not to forecast a given year.

\paragraph{Taxes as written, taxes as paid.} The main model uses statutory tax
rates. What protects the poorer side is what the rich actually pay. In the
United States the effective rate of the very top fell long before the
statutory one, and by 2010 it was barely above the average rate
\cite{saezzucman2019}. In France the
effective rate of the top 0.01\% measured in national accounts rose after
1980, yet the very top grew; the largest fortunes pay much less than that
group as a whole, mostly because their income stays inside holding companies
\cite{ipp2023}.
Offshore evasion adds to this. It is concentrated at the very top: in
Scandinavia, the richest 0.01\% of households evade about a quarter of the
taxes they owe \cite{alstadsaeter2019}. Wealth held in tax havens grew
sharply in the 1980s and 1990s \cite{faye2025}, the same years in which top
tax rates fell. Part of what we attribute to lower tax rates may therefore
come from easier avoidance and evasion.

\paragraph{How good are the data at the top?} Hidden wealth means that the
measured top shares are probably too low \cite{alstadsaeter2019}. Other
methods give a smaller rise of US top shares after 1980 than the one used
here \cite{smith2023}. Our bands do not include this uncertainty of the data.
For the top 1\%, the top 10\% and the poorer half the series are more stable;
for the top 0.01\% they are not, and statements about the very top should be
read with this in mind.

\paragraph{History and the network of trades.} The model starts from the
observed distribution of 1913. For most of the distribution this starting
point is forgotten within decades. At the very top it is not
(Sec.~\ref{sec:top}): the model keeps the shape of the 1913 tail for a
century. The data forget faster. The missing ingredient is likely the large
and memoryless volatility of concentrated fortunes, and the turnover it
produces \cite{gomez2023,gabaix2016}. The network of trades is a second
simplification. Any two agents can trade in the model. Real exchanges are
structured by markets, social classes and a few central actors. Models with
social classes \cite{borba2025,borba2026} and with a structured network of
exchanges are natural extensions, and can be calibrated in the same way.

\paragraph{A closed economy with common rules.} The model describes a closed
economy: no wealth comes from abroad, and none leaves. Yet a growing part of
the largest fortunes rests on profits earned in other countries, which may
explain part of the rise of the very top after 1980. The model also applies
the same rules of exchange to everybody. Only asset prices and effective
taxes depend on wealth. Access to credit, to markets and to profit may
differ between groups, and such differences can outlast the fortunes
themselves: fortunes change hands, rules remain. Open economies, where wealth
flows in at the centre and out at the periphery, and rules that depend on
the group are left for future work.

\paragraph{Inflation and housing.} The model has no inflation, which
favoured indebted middle-class households in the 1970s \cite{doepke2006}. It
treats housing only through its price relative to equity, so the recovery of
the US middle class after 2010 is beyond it. An exchange of two assets whose
relative price emerges from the trades \cite{delsantoro2026} could describe
it.

\paragraph{Next steps.} The main model uses the statutory top rate, while its
own evidence points to the tax actually paid: effective rates compress the
very top, and France grew at the top despite high statutory rates. Driving
the protection with effective tax rates by group is therefore the first
step. Because effective and statutory rates moved differently in the two
countries, it may also separate the baseline protection from its tax
coupling. Besides this, the threshold of saving, the very top and housing,
more countries would raise the number of independent observations, and
simulation-based inference with neural networks would extract more from the
same simulations.

\section{Conclusions}

The United States and France are among the richest countries in the world,
and both have grown a great deal. Growth has not been shared evenly. We
draw five conclusions.

First, policy acts at two speeds, fixed by the exchange dynamics, not by
the policy itself. After a change, the distribution relaxes in two modes, with
times that do not depend on the policy and are similar in both countries: within a
decade between the poorer half and the top 10--1\%, over a generation
between the middle class and the top 1\%. This is the main physical lesson
of the kinetic description. Measures that change the yearly flows build up
on these two times; shocks to the stock, such as asset-price booms, move
wealth at once and for decades.

Second, a simple exchange model, driven by observed taxes, asset prices, wages
and saving rates, follows a century of wealth shares in both countries with
eight fitted parameters. Fitted on the decades before 1990 and given the
later inputs, it reproduces the next thirty years of the top 1\% share,
though not the whole distribution. This predictive power is conditional on
the observed saving rates, which themselves carry information on past
accumulation.

Third, the tide did not lift all boats. Since 1980, the richer the group,
the faster its wealth grew, in the data and in the model; the poorer half of
Americans gained almost nothing.

Fourth, nor did wealth trickle down. Higher taxes at the top protect the
poorer side of each exchange: this is the economic reading, supported by
cross-country evidence that cuts at the top raise inequality without raising
growth, and by the compression of the very top that measured effective tax
rates reproduce in the model. On this reading, lower top taxes left the poorer half poorer, in the
United States and, as a mirror test, in France. The fall of middle-class
saving and the stock-market boom concentrated wealth as much. Wealth shares
alone favour the sign of the tax effect; they cannot prove it. In the model,
the minimum wage did not change wealth: income turns into wealth only
through saving, and the poorer half saves almost nothing.

Fifth, the very top is where the model is weakest: it keeps the shape of
the 1913 tail for a century, while the data change it in twenty years.

What remains to be studied is as important: protection driven by the taxes
actually paid, the threshold below which people cannot save, the dynamics of the largest fortunes, housing as a separate
asset, and the structure of the network of exchanges.

To act on inequality, one must know which levers matter, by how much and how
fast. Only models calibrated on data, and tested on data they have not seen,
can say this. They can inform policy, provided their limits are stated with
the same care as their results.

\begin{acknowledgments}
This work was supported by CONICET (Grant No. PIP 2022-2024
GI-11220210100208CO) and CNEA, Argentina. The author thanks Sebasti\'an Rivas
for discussions on the role of external wealth and unequal rules, and Celia
Anteneodo for her interest and encouragement.
\end{acknowledgments}

\section*{Data Availability}

The code, the processed input data, the posterior samples and the results
that support the findings of this article are openly available
\cite{rivas2026code}. The input series were obtained from public sources:
wealth shares and wage shares from the World Inequality Database
\cite{wid2025}; top tax rates from Ref.~\cite{piketty2014}; saving rates by
wealth group from Refs.~\cite{saez2016,garbinti2021}; and asset prices from
the Jord\`a--Schularick--Taylor macrohistory database \cite{jorda2019}.

\section*{AI Use Disclosure}
The author used Claude (Anthropic; Claude Opus 5.5 and earlier versions of
the same model family) throughout this work. The tool helped to write and
debug the simulation, inference and plotting code; to retrieve and process
the data series; to search and summarize the literature; and to draft and
revise the text. The author designed the model and the questions, chose
every ingredient and test, ran the production simulations on his own
computer, and decided which results to report. The author checked the code
with numerical tests and independent runs, compared every number in the
text with the simulation output, and verified each reference against the
original source. The author takes full responsibility for the content.

\bibliography{refs}

\clearpage\onecolumngrid
\def\smpage#1{\clearpage\thispagestyle{empty}\noindent
  \makebox[0pt][l]{\hspace*{-\dimexpr1in+\oddsidemargin+\hoffset\relax}%
  \raisebox{\dimexpr-\paperheight+1in+\topmargin+\headheight+\headsep+\voffset+\topskip\relax}[0pt][0pt]{%
  \includegraphics[page=#1,width=\paperwidth,height=\paperheight]{sm.pdf}}}}
\smpage{1}
\smpage{2}
\smpage{3}
\smpage{4}
\smpage{5}
\smpage{6}
\smpage{7}
\smpage{8}
\smpage{9}
\smpage{10}
\smpage{11}
\smpage{12}
\smpage{13}
\smpage{14}
\smpage{15}
\smpage{16}
\smpage{17}
\smpage{18}
\smpage{19}

\end{document}